\documentclass[aps,prl,twocolumn,amsmath,amssymb,superscriptaddress,floatfix,10pt]{revtex4-2}

\usepackage{graphicx}
\usepackage{bm}
\usepackage{braket}
\usepackage{hyperref}
\hypersetup{backref=true,
 pdfnewwindow=true, colorlinks=true,
 linkcolor=blue, anchorcolor=blue,
 citecolor=blue, filecolor=blue,
 menucolor=blue, urlcolor=blue}
\newcommand{\Ebar}{\bar E}

\begin{document}

\title{Light-induced orbital magnetization and Kerr response of metals}
\author{Shashi B. Mishra}
\email{mshashi125@gmail.com}
\affiliation{Mechanical Engineering, University of California, Riverside, California 92521, USA}
\thanks{Current address: Department of Electrical and Computer Engineering, University of Maryland, College Park, Maryland 20742, USA}

\date{\today}

\begin{abstract}
    Circularly polarized light magnetizes metals via the inverse Faraday effect, yet how this magnetization relates to the Kerr response of a probe remains unclear. We calculate the orbital magnetization and the population-mediated Kerr response from the same photoexcited electronic state. In the clean dc limit of the probe, the photoinduced Hall conductivity measures the sensitivity of the orbital magnetization to its reference chemical potential. At optical frequencies, the conductivity peaks near the pump photon energy and depends more strongly on carrier relaxation than the magnetization. For Cu, Au, Pd, Pt, Ta, and W films, a common linewidth yields Kerr magnitudes within about a factor of three of experiment, although discrepancies remain in the Kerr phase.
\end{abstract}

\maketitle

{\em Introduction.}---Circularly polarized light induces a time-averaged magnetization in matter, known as the inverse Faraday effect (IFE)~\cite{Pitaevskii1960,van1965,Pershan1966}.  In metal films and nanostructures~\cite{Cheng2020,Sinha-Roy2020}, this effect is detected optically via the specular IFE~\cite{Kruglyak2005b,Kruglyak2005,Ortiz2023}, in which a weak probe reflected from the illuminated film acquires a pump-induced Kerr rotation and ellipticity. The resulting Kerr signal is often interpreted as a direct measure of the induced magnetic moment or spin polarization~\cite{Cheng2020,Choi2019,Ortiz2026}. Yet the magnetization inferred from such measurements can differ by orders of magnitude from theoretical predictions~\cite{Hareau2025}.

While the spin moment follows directly from the light-driven electronic state~\cite{Shashi2023,Mishra2025,Berritta2016}, the orbital moment combines the self-rotation of Bloch electrons with their itinerant circulation, governed by the Berry curvature~\cite{Thonhauser_2005,Xiao_2005,Ceresoli_2006,Shi_2007,Xiao2010}. Existing free-carrier and kinetic models of the IFE~\cite{HERTEL2006L1,Hurst2018,Sharma2024,Hasan2026} and calculations based on atom-centered angular-momentum~\cite{Battiato2014,Berritta2016,Adamantopoulos2025} omit the itinerant contribution in real metals. We recently developed a gauge-invariant formulation of the orbital IFE that incorporates this itinerant contribution~\cite{companion}. Our calculations show that orbital moments exceed spin moments in most transition metals, often by an order of magnitude. This formulation is closely related to recent quantum-geometric descriptions of optical responses~\cite{Tazuke2025,Yoshida2026,Sarkar2025,Lin2026,Tazuke2026} and gauge-covariant orbital operators~\cite{Sastges2026,Ahuja2026}. How these orbital moments are reflected in a Kerr measurement remains unclear.

The probe senses the pump-induced change in the optical conductivity, which determines the Kerr rotation and ellipticity~\cite{Svirko1994}. Even in equilibrium, the frequency-integrated magnetic circular dichroism of a crystal captures only part of its orbital magnetization~\cite{Souza2008}. The relationship becomes even less direct out of equilibrium. In bulk Au, the specular signal was attributed to pump-induced circular dichroism arising from a spin-flip nonlinearity of free-electron absorption~\cite{Zheludev1995}. In ferromagnets, photoexcited carriers can break the proportionality between the Kerr signal and the magnetization~\cite{Koopmans2000}. Although the Kerr response of photoexcited semiconductors has recently been calculated from the time-evolved density matrix~\cite{EskandariAsl2026}, a quantitative first-principles connection between the photoexcited electronic state and the specular IFE of nonmagnetic metal films remains to be established.

Here, we calculate the orbital magnetization and photoinduced Hall conductivity of a light-driven metal from the same density matrix. In the clean dc limit of the probe, the Hall conductivity equals $-e$ times the derivative of the orbital magnetization with respect to its reference chemical potential. At optical frequencies, the Hall response develops a resonance at the pump photon energy. Its height scales as $1/[\eta(\eta+\eta_p)]$, where $\eta$ and $\eta_p$ are the pump and probe linewidths, whereas the orbital moment scales approximately as $1/\eta$. We test the calculated Kerr response against three independent experiments involving different film thicknesses and illumination geometries~\cite{Ortiz2023,Kruglyak2005,Choi2019}. For six 20-nm metal films~\cite{Ortiz2023}, a common linewidth yields Kerr magnitudes within about a factor of three of experiment. The calculated Kerr phases agree with experiment in Pd and Pt, while substantial discrepancies remain in Ta and W.

{\em Light-driven state and orbital moment.}---We consider independent electrons driven by a monochromatic, circularly polarized field of frequency $\omega$ and intensity $I$ that propagates along $\hat{\bm z}$. The light--matter coupling is treated in the electric-dipole approximation and switched on adiabatically, which introduces an energy broadening $\eta$~\cite{Shashi2023}. To second order in the interband coupling $V$~\cite{companion}, the pump generates a time-averaged, $\bm k$-diagonal correction $\delta\rho_{\bm k}$ to the equilibrium density matrix. In the Bloch basis, its diagonal elements represent occupation changes (photoexcited electrons and holes), while its off-diagonal elements represent interband coherences. The induced change in a one-body observable per unit volume is
\begin{align}
\label{eq:trace}
\delta\braket{\hat O}=\int\!\frac{d^3k}{(2\pi)^3}\,{\rm Tr}\big[\delta\rho_{\bm k}\,O_{\bm k}\big].
\end{align}
Setting $O=-(e/m_e)S_z$, where $-e$ and $m_e$ are the electron charge and mass, yields the spin IFE~\cite{Shashi2023}. We report magnetic moments per atom by multiplying the corresponding magnetization by the atomic volume. All quantities are evaluated by Wannier interpolation~\cite{Marzari2012,Stepan2021} of relativistic density-functional band structures~\cite{Giannozzi2017}, with $\eta=0.1$~eV unless stated otherwise (computational details in Supplemental Material~\cite{SI}).\nocite{Perdew_1996,Hamann2013,Pizzi2020,Lopez2012,Ponce2016}

The orbital moment requires more care, because the position operator is not a $\bm k$-local matrix in the Bloch basis~\cite{Ceresoli_2006}. Following Ref.~\cite{companion}, we use the orbital-moment matrix
\begin{align}
\label{eq:mhat}
\hat m^z_{nm}(\mu)=m^{{\rm self}}_{nm}+\frac{e}{\hbar}\big(\mu-\Ebar_{nm}\big)\Omega_{nm},
\end{align}
where $\Ebar_{nm}=\frac12(E_n+E_m)$ and $\mu$ is a reference chemical potential. The self-rotation ($m^{\rm self}_{nm}$) and Berry-curvature ($\Omega_{nm}$) matrices are constructed from covariant $\bm k$-derivatives that exclude the degenerate subspaces of bands $n$ and $m$ (Sec.~II~\cite{SI}), and the second, energy-weighted term defines the itinerant moment $\hat m^{\rm itin}$. For equilibrium occupations, ${\rm Tr}[f\hat m]$ reproduces the modern theory of orbital magnetization~\cite{Ceresoli_2006,Shi_2007,Xiao2010}, in which $(\mu-E)$ is the energy of a carrier measured from a reservoir at $\mu$~\cite{Xiao_2005}. Because both $\delta\rho_{\bm k}$ and $\hat m$ transform covariantly under unitary rotations within degenerate subspaces, the resulting orbital IFE $M^{\rm orb}={\rm Tr}[\delta\rho\,\hat m]$ is gauge invariant~\cite{companion}. Extending the equilibrium expression to photoexcited carriers requires an additional assumption, since gauge invariance alone does not determine their energy weight. We retain $(\mu-E)$ with $\mu=E_{\rm F}$, the chemical potential of the surrounding unilluminated metal. The optical response derived below is independent of this choice.

\begin{figure}[!t]
\centering
\includegraphics[width=\columnwidth]{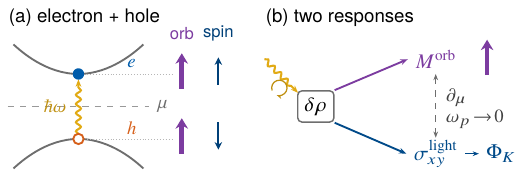}
\caption{\label{fig:schematic} \textbf{Orbital magnetization and optical Hall response of a photoexcited metal.}  (a) Absorption of a photon of energy $\hbar\omega$ promotes an electron from band $n$ to band $m$, leaving a hole. The energy weighting of their Berry curvatures gives a contribution $-e\omega\bar\Omega$ to the itinerant moment that is independent of $\mu$ [Eq.~\eqref{eq:pair}]. The electron and hole spin moments nearly cancel in the illustrated transition. (b) The driven density matrix $\delta\rho$ determines the orbital moment $M^{\rm orb}$ and, through its block-diagonal part, the photoinduced Hall conductivity $\sigma^{\rm light}_{xy}$ entering the probe Kerr angle. In the clean dc limit, Eq.~\eqref{eq:hall} relates the Hall conductivity to the derivative of the block-diagonal orbital magnetization with respect to $\mu$.}
\end{figure}

{\em Electron--hole orbital moments.}---The energy weight has a direct consequence for the resonant populations.  For a resonant transition $n\to m$ ($E_m-E_n=\hbar\omega$), between states chosen to diagonalize the Berry-curvature matrix within their degenerate groups, the itinerant moment changes by
\begin{align}
\label{eq:pair}
\hat m^{\rm itin}_{mm}-\hat m^{\rm itin}_{nn}=-e\omega\bar\Omega+\frac{e}{\hbar}\big(\mu-\Ebar_{nm}\big)\big(\Omega_m-\Omega_n\big).
\end{align}
Here, $\Omega_n\equiv\Omega_{nn}$ and $\bar\Omega=\frac12(\Omega_m+\Omega_n)$. The first term is independent of the reference chemical potential $\mu$ [Fig.~\ref{fig:schematic}(a)]. Photon absorption lowers the energy weight $(\mu-E)$ by $\hbar\omega$. Consequently, even when both states carry the same Berry curvature $\Omega$, the electron--hole pair contributes an itinerant moment of $-e\omega\Omega$. No analogous energy-weighted contribution exists for the spin~\cite{Shashi2023}. To quantify the cancellation between the electron and hole contributions, $M_e$ and $M_h$, we define the normalized net moment $|M_e+M_h|/(|M_e|+|M_h|)$. Across 29 nonmagnetic transition metals, the median surviving fraction is $0.68$ for the itinerant orbital moment and only $0.03$ for spin~\cite{companion}. In Pt, however, the itinerant moment of $-0.29\,\mu_B$ per atom is nearly compensated by a self-rotation contribution of $+0.24\,\mu_B$ per atom at $1.58$~eV and $10^{16}$~W/m$^2$. The resulting small orbital moment is particularly sensitive to $\mu$.

\begin{figure*}[!t]
\centering
\includegraphics[width=0.95\textwidth]{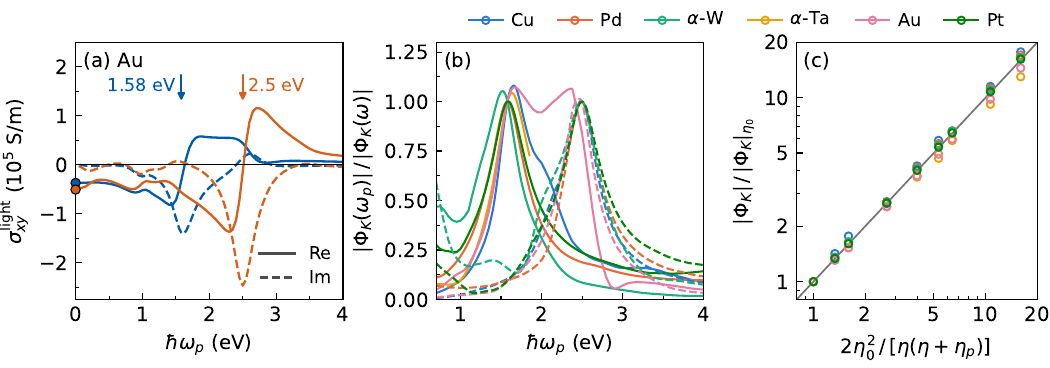}
\caption{\label{fig:probe} \textbf{Resonance of the optical response near the pump photon energy.} (a) Real (solid) and imaginary (dashed) parts of the photoinduced Hall conductivity of Au for pump photon energies of $1.58$ and $2.5$~eV (arrows) at $10^{16}$~W/m$^2$. Circles indicate the clean dc values from Eq.~\eqref{eq:hall}. (b) Kerr magnitudes of $20$~nm films, normalized to their values at $\omega_p=\omega$, for pump photon energies of $1.58$~eV (solid) and $2.5$~eV (dashed). Optical data for Ta extend to $1.85$~eV. We use $\eta=\eta_p=0.1$~eV. (c) Kerr magnitudes at equal pump and probe energies of $1.58$~eV for nine linewidth combinations, normalized to the result at $\eta=\eta_p=\eta_0=0.1$~eV and calculations use a $\sigma^+$ pump. The diagonal represents the predicted scaling $2\eta_0^2/[\eta(\eta+\eta_p)]$. }
\end{figure*}

{\em Probe response of the driven state.}---To determine how the photoexcited state affects a reflected probe of frequency $\omega_p$, we calculate the pump-induced antisymmetric optical conductivity $\sigma^{\rm light}_{xy}(\omega_p)$. For pulses long compared with $\hbar/2\eta$, we model the pumped metal as a stationary medium with density matrix $\rho_s=\rho_0+\delta\rho^{\rm bd}_{\bm k}$. Here $\rho_0$ is the equilibrium density matrix and $\delta\rho^{\rm bd}_{\bm k}$ is the part of $\delta\rho_{\bm k}$ that is block diagonal in the degenerate groups, with $G(a)$ the group of state $a$. It contains the populations and the coherences within degenerate subspaces and, unlike the inter-group coherences, commutes with the unperturbed Hamiltonian. We refer to the resulting response as population mediated; pathways in which the probe acts between the two pump interactions and the finite-frequency contribution of the inter-group coherences are not included (Sec.~II~\cite{SI}). To first order in the probe field, the interband Kubo formula gives
\begin{equation}
\label{eq:kubo_rho}
\sigma_{\alpha\beta}(\omega_p)=\frac{ie^2}{\hbar}\!\int\!\!\frac{d^3k}{(2\pi)^3}\!\!\sum_{G(a)\neq G(b)}\!\!\frac{(E_a-E_b)\,A^\alpha_{ba}\,[A^\beta,\rho_s]_{ab}}{\hbar\omega_p-(E_a-E_b)+i\eta_p},
\end{equation}
where $A^\beta_{ab}=i\braket{u_a|\partial_{k_\beta}u_b}$ is the Berry connection, the sum runs over pairs of states in different groups, $A^\beta$ in the commutator retains only inter-group elements, and $\eta_p$ is the probe broadening. Replacing $\rho_s$ with $\delta\rho^{\rm bd}_{\bm k}$ yields the pump-induced conductivity tensor $\delta\sigma_{\alpha\beta}$. We retain its antisymmetric part, $\sigma^{\rm light}_{xy}=\frac12(\delta\sigma_{xy}-\delta\sigma_{yx})$, which is linear in the pump intensity, odd in pump helicity, and invariant under rotations within degenerate subspaces.

The dc Hall response of $\delta\rho^{\rm bd}$ and its itinerant orbital moment contain the same Berry-curvature trace. Because the itinerant term of Eq.~\eqref{eq:mhat} is linear in the reference chemical potential, differentiating at fixed driven state and band structure gives
\begin{align}
\label{eq:refsens}
\left.\frac{\partial M^{\rm orb}}{\partial\mu}\right|_{\delta\rho,H}=\frac{e}{\hbar}\!\int\!\frac{d^3k}{(2\pi)^3}{\rm Tr}\big[\delta\rho_{\bm k}\hat\Omega_{\bm k}\big],
\end{align}
where $\hat\Omega_{\bm k}$ denotes the matrix $\Omega_{nm}$. In the clean dc limit of the probe ($\omega_p,\eta_p\to0$), the energy ratio in Eq.~\eqref{eq:kubo_rho} approaches $-1$ and its trace reduces to the Berry-curvature trace of $\delta\rho^{\rm bd}$, yielding
\begin{align}
\label{eq:hall}
\lim_{\omega_p,\eta_p\to0}\sigma^{\rm light}_{xy}(\omega_p)=-e\left.\frac{\partial M^{\rm orb}_{\rm bd}}{\partial\mu}\right|_{\delta\rho,H},
\end{align}
where $M^{\rm orb}_{\rm bd}$ is the orbital magnetization of $\delta\rho^{\rm bd}$ and the pump broadening $\eta$ stays finite. For pure occupation changes, the curvature trace is proportional to the change in the intrinsic anomalous Hall conductivity~\cite{Xiao2010}. Equation~\eqref{eq:hall} thus describes a photoinduced anomalous Hall effect, analogous to driven graphene~\cite{Oka2009,McIver2020,Sato2019}.

Equation~\eqref{eq:hall} follows directly from the energy weighting of the itinerant moment in Eq.~\eqref{eq:mhat}. The derivative is evaluated at fixed band structure and photoexcited density matrix, whereas the occupations vary with chemical potential in the St\v{r}eda relation~\cite{Streda1982}. Although photoexcitation conserves the total particle number, ${\rm Tr}\,\delta\rho=0$, the electron and hole states generally carry different Berry curvatures. Their contributions to the dc Hall conductivity therefore need not cancel. For Pt, increasing the reference chemical potential by approximately $0.08$~eV above $E_{\rm F}$ reverses the calculated orbital moment at $1.58$~eV.

{\em Resonance at the pump energy.}---The pump predominantly excites transitions with $E_m-E_n\simeq\hbar\omega$. Since the energy denominators in Eq.~\eqref{eq:kubo_rho} select transitions with $E_a-E_b\simeq\hbar\omega_p$, the probe resonantly samples the photoexcited transitions when $\omega_p\simeq\omega$. At low frequencies, the imaginary part of $\sigma^{\rm light}_{xy}$ vanishes, while its real part approaches the dc response [Fig.~\ref{fig:probe}(a)]. The clean dc value of Eq.~\eqref{eq:hall} is recovered as the probe linewidth also vanishes. Near the pump photon energy, the imaginary part develops an absorptive peak accompanied by a dispersive feature in the real part. In Au, both features shift as the pump photon energy increases from $1.58$ to $2.5$~eV. For both pump energies, the maximum of $|\sigma^{\rm light}_{xy}|$ lies within 0.03~eV of the pump photon energy in all six metals (Fig.~S1 and Sec.~III~\cite{SI}). Including the film optics described below, we find that the Kerr magnitude peaks within $0.1$~eV of the pump photon energy for both pump energies [Fig.~\ref{fig:probe}(b)]. In Au pumped at $1.58$~eV, optical dispersion near the interband edge broadens the resonance into a plateau extending to $2.4$~eV.

\begin{figure}[!t]
\centering
\includegraphics[width=0.95\linewidth]{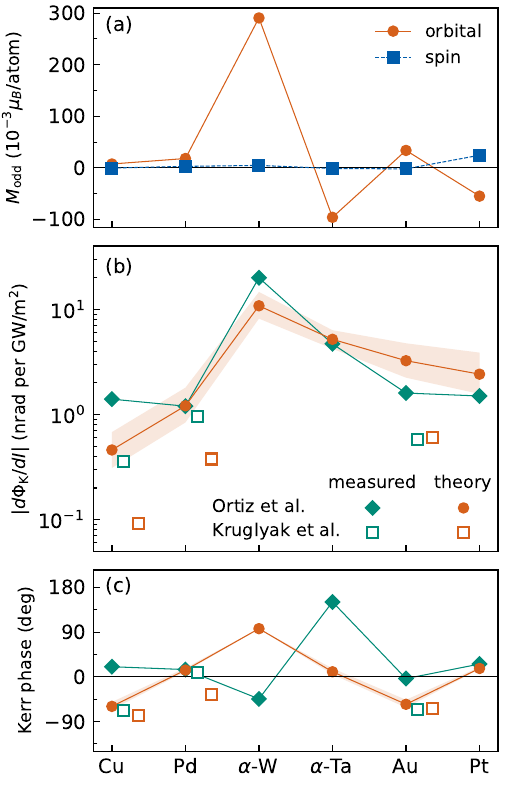}
\caption{\label{fig:expt} \textbf{Light-induced magnetic moments and experimental Kerr responses near 1.58~eV.} (a) Helicity-odd orbital and spin moments per atom, $M_{\rm odd}=\frac12[M(\sigma^+)-M(\sigma^-)]$, at $10^{16}$~W/m$^2$. (b) Kerr magnitude per incident pump irradiance and (c) Kerr phase. Diamonds and circles denote the measurements of Ortiz {\it et al.}~\cite{Ortiz2023} and the corresponding calculations for $20$~nm films. Shaded regions indicate thickness variations from $16$ to $24$~nm in this geometry. Green and orange open squares denote the measurements of Kruglyak {\it et al.}~\cite{Kruglyak2005} and their corresponding calculations.  Calculations use $\eta=\eta_p=0.1$~eV.}
\end{figure}

The resonant enhancement has a characteristic dependence on the pump and probe linewidths. As with injection currents and optical spin or orbital moments~\cite{Sipe2000,Nastos2007,Sarkar2025,Cao2024}, the photoexcited populations reflect the product of an injection rate and a relaxation time. As a function of transition energy, they form a Lorentzian of half width $\eta$ centered at $\hbar\omega$ with integrated weight $\propto 1/\eta$, which the probe convolves with a Lorentzian of half width $\eta_p$. Provided that the joint density of states and optical matrix elements vary slowly over these linewidths, the convolution produces an absorptive peak in ${\rm Im}\,\sigma^{\rm light}_{xy}$ with a full width at half-maximum of $2(\eta+\eta_p)$ and height proportional to $1/[\eta(\eta+\eta_p)]$. For equal linewidths, the resonant optical response therefore scales as $\eta^{-2}$, compared with approximately $\eta^{-1}$ for the orbital moment~\cite{companion}. Varying $\eta$ and $\eta_p$ independently between $0.025$ and $0.1$~eV changes the film Kerr magnitudes by factors of up to $18$, following the $1/[\eta(\eta+\eta_p)]$ scaling within $20\%$ in all six metals [Fig.~\ref{fig:probe}(c)].

{\em Kerr response of metal films.}---Table~\ref{tab:kerr} and Fig.~\ref{fig:expt}(a) give the moments at $1.58$~eV, the photon energy at which Ortiz {\it et al.}~\cite{Ortiz2023} measured the specular IFE of $20$~nm films of Cu, Pd, Pt, $\alpha$-Ta, $\alpha$-W and Au. The magnitude of the orbital moment is larger than that of the spin moment in all six metals, by factors ranging from $2$ in Pt to $70$ in Ta. W and Ta exhibit the largest orbital moments and the largest measured Kerr magnitudes, whereas Pt has the largest spin moment~\cite{Mishra2025,Adamantopoulos2025}. At $\mu=E_{\rm F}$, the orbital moment and measured Kerr rotation have the same sign in five of the six metals, including the sign reversal in Ta. The limitations of this correspondence become evident in Pt and Au. Their orbital moments have opposite signs and differ in magnitude by a factor of $1.6$, yet their measured Kerr rotations have the same sign and comparable magnitudes.

We therefore compute the complex Kerr angle directly,
\begin{equation}
\label{eq:phik}
\Phi_K=\theta_K+i\epsilon_K=i\,\frac{r_+-r_-}{r_++r_-},
\end{equation}
where $\theta_K$ is the rotation, $\epsilon_K$ is the ellipticity, and $r_\pm$ are the reflection amplitudes of the two circularly polarized probe components, with $n_\pm^2=\epsilon_{xx}\pm i\epsilon_{xy}$ and $\epsilon_{\alpha\beta}=\delta_{\alpha\beta}+i\sigma_{\alpha\beta}/(\epsilon_0\omega_p)$.  For a half-space at normal incidence, Eq.~\eqref{eq:phik} reduces to
\begin{equation}
\label{eq:kerr}
\Phi_K=-\frac{\sigma^{\rm light}_{xy}(\omega_p)}{\sigma_{xx}(\omega_p)\sqrt{1+i\sigma_{xx}(\omega_p)/(\epsilon_0\omega_p)}},
\end{equation}
with $\sigma_{xx}$ taken from tabulated optical constants~\cite{Johnson1972,Johnson1974,Weaver1975,Ordal1988,Tselin2024}. The measured films are comparable in thickness to the skin depth, pumped through the sapphire substrate and probed from the top surface. We therefore evaluate $r_\pm$ with a transfer matrix in which, at each depth $z$, the pump-induced $\epsilon_{xy}$ scales with the local squared-field factor $P(z)=|\bm E(z)|^2/E_0^2$ of the pump, where $E_0$ is its incident vacuum amplitude. Reflection and screening reduce the depth-averaged pump-field factor $\langle P\rangle$ to $0.08$--$0.36$, while thin-film interference enhances the Kerr angle by a factor of $1.3$--$1.9$ and shifts its phase by $30^\circ$--$54^\circ$ relative to the half-space (Sec.~IV~\cite{SI}).

For the $20$-nm films of Ortiz {\it et al.}~\cite{Ortiz2023}, the calculated Kerr magnitudes span $0.46$--$10.8$~nrad per GW/m$^2$, with the smallest response in Cu and the largest in W [Fig.~\ref{fig:expt}(b), Table~\ref{tab:kerr}]. The calculated-to-measured ratios range from $0.33$ in Cu to $2.0$ in Au, with a geometric mean of $0.93$. The calculation reproduces the measured ordering apart from the interchange of Cu and Pd. Accounting for pump attenuation inside the films is essential. The half-space calculation with the incident vacuum field overestimates the measured magnitudes by a geometric-mean factor of $3.3$ and by a factor of $16$ in Pt. The optical calculation also explains the common sign of the Kerr rotations in Pt and Au despite their opposite orbital moments. 

With a common sign convention for all six metals, the calculated Kerr phases agree with the measurements of Ortiz {\it et al.}~\cite{Ortiz2023} within $9^\circ$ in Pd and Pt [Fig.~\ref{fig:expt}(c)]. The discrepancies are approximately $50^\circ$ in Au, $80^\circ$ in Cu and $140^\circ$ in Ta and W. In the latter two metals, the calculated rotation has the opposite sign from experiment. The linewidth models examined in Table~S3~\cite{SI} change the phases by at most $24^\circ$, suggesting that additional optical pathways may contribute to the measured response.

\begin{table*}[!t]
\caption{\label{tab:kerr} \textbf{Light-induced magnetic moments, Hall conductivities and Kerr responses.} All values are for $\hbar\omega=\hbar\omega_p=1.58$~eV, a $\sigma^+$ pump and $\eta=\eta_p=0.1$~eV.  Helicity-odd orbital and spin moments $M_{\rm odd}$ in $10^{-3}\,\mu_B$ per atom, and the optical and clean dc [Eq.~\eqref{eq:hall}] Hall conductivities in $10^5$ and $10^4$~S/m, respectively, at $I=10^{16}$~W/m$^2$.  Only the moments include contributions from bands outside the Wannier manifold~\cite{companion}.  Kerr rotation $d\theta_K/dI$ and magnitude $|d\Phi_K/dI|$ in nrad per GW/m$^2$, and phase $\arg\Phi_K$ in degrees.  Bulk denotes the half-space calculation of Eq.~\eqref{eq:kerr} with the incident vacuum pump field and film the calculation for the $20$~nm films; the measurements are from Ref.~\onlinecite{Ortiz2023}.}
\begin{ruledtabular}
\begin{tabular}{lcc@{\hspace{1.4em}}c@{\hspace{1.4em}}cccccccc}
    & \multicolumn{2}{c}{$M_{\rm odd}$} & & & & \multicolumn{3}{c}{$|d\Phi_K/dI|$} & \multicolumn{3}{c}{$\arg\Phi_K$ (deg)} \\
    & orb. & spin & $d\theta_K/dI$ (meas.) & $\sigma^{\rm light}_{xy}(\omega_p)$ & $\sigma^{\rm light}_{xy}(0)$ & bulk & film & meas. & bulk & film & meas. \\
\hline
Cu & $+7.5$ & $-0.41$ & $+1.3$ & $-0.08-0.22i$ & $-1.88$ & $0.91$ & $0.46$ & $1.4$ & $-101$ & $-60$ & $+20$ \\
Pd & $+18.1$ & $+2.82$ & $+1.2$ & $+0.02-2.14i$ & $-10.8$ & $6.2$ & $1.21$ & $1.2$ & $-26$ & $+14$ & $+15$ \\
$\alpha$-W & $+291$ & $+4.74$ & $+14.3$ & $-1.41-10.2i$ & $-32.0$ & $48.7$ & $10.8$ & $20$ & $+62$ & $+97$ & $-44$ \\
$\alpha$-Ta & $-96.0$ & $-1.39$ & $-4.1$ & $-0.17-1.11i$ & $-6.36$ & $11.2$ & $5.19$ & $4.7$ & $-45$ & $+10$ & $+151$ \\
Au & $+33.8$ & $-1.95$ & $+1.6$ & $-0.33-1.39i$ & $-3.70$ & $5.9$ & $3.25$ & $1.6$ & $-98$ & $-55$ & $-4$ \\
Pt & $-54.9$ & $+24.4$ & $+1.4$ & $+0.32-14.9i$ & $-43.8$ & $24.1$ & $2.42$ & $1.5$ & $-18$ & $+17$ & $+26$ \\
\end{tabular}
\end{ruledtabular}
\end{table*}

We further test the calculation against measurements in different film geometries using the same linewidths. For Cu, Pd, and Au films pumped and probed from the same side~\cite{Kruglyak2005}, the ratios of calculated to measured Kerr magnitudes are $0.26$, $0.40$ and $1.05$, respectively [Fig.~\ref{fig:expt}(b)], and the calculated phases agree within about $10^\circ$ in Cu and Au [Fig.~\ref{fig:expt}(c)]. For $30$-nm films on sapphire~\cite{Choi2019}, the calculated Au-to-Pt rotation ratio of $0.57$ is close to the measured value of $0.64$, whereas the Cu rotation is substantially underestimated. The normalization and sign conventions of these comparisons are given in Sec.~VI~\cite{SI}. The common linewidth of $0.1$~eV provides an effective description of optical dephasing and population relaxation. Using electron--phonon linewidths alone overestimates the measured Kerr magnitudes on average (Table~S3~\cite{SI}), highlighting the importance of additional scattering and carrier redistribution~\cite{Wilson2020}.

{\em Discussion.}---The orbital magnetization and the photoinduced Hall conductivity arise from the same driven density matrix but depend on different properties of the photoexcited states. The orbital magnetization combines self-rotation and energy-weighted Berry curvature, whereas the optical Hall conductivity selects transitions resonant with the probe. In the clean dc limit, the Hall conductivity measures the dependence of the orbital magnetization on its reference chemical potential. At optical frequencies, the resonance near the pump photon energy makes the Kerr response particularly sensitive to carrier relaxation and dephasing. The optical response is independent of the energy weight assumed for the nonequilibrium orbital moment.

For six 20-nm metal films, a common linewidth reproduces the measured Kerr magnitudes within about a factor of three and closely captures their material dependence~\cite{Ortiz2023}. Additional measurements~\cite{Kruglyak2005,Choi2019} support the calculated Kerr phase in Au and the relative rotations of Au and Pt, while revealing a systematic underestimation of the Cu response. The large phase discrepancies in Ta and W motivate a microscopic treatment of relaxation and additional pump--probe pathways. Two-color measurements of Kerr rotation and ellipticity offer a direct test of the predicted resonance. As the pump photon energy is tuned, the resonance should follow it, with a line shape modified by the optical properties of the film.

\begin{acknowledgments}
I thank S.~Coh and R.~B.~Wilson for initial discussions. I acknowledge the Texas Advanced Computing Center (TACC) at The University of Texas at Austin (http://www.tacc.utexas.edu) for providing computational resources through the ACCESS program under award No.~PHY250052.
\end{acknowledgments}

\bibliography{pap_prl}

\end{document}